\documentclass[sigconf,natbib=true]{acmart}

\usepackage{balance}

\usepackage[utf8]{inputenc}
\usepackage{amsmath}
\usepackage{graphicx}
\usepackage{hyperref}
\usepackage{graphicx} 
\usepackage{booktabs}
\usepackage{multirow}
\usepackage{pgfplots}
\pgfplotsset{compat=1.17}
\usepackage{amsmath}
\usepackage{tabularx}
\usepackage{array}

\AtBeginDocument{%
  }

\setcopyright{acmlicensed}
\copyrightyear{2026}
\acmYear{2026}
\acmDOI{XXXXXXX.XXXXXXX}

\setcopyright{none}
\renewcommand\footnotetextcopyrightpermission[1]{} 
\begin{document}

\title{Overview of the NTCIR-19 R2C2 (RAG~Responses:~Confident~and~Correct?)~Task}


\author{Sijie Tao}
\email{sijietao@nii.ac.jp}
\orcid{0000-0002-6751-5303}
\affiliation{%
  \institution{National Institute of Informatics}
  \city{Tokyo}
    \country{Japan}
}

\author{Hanpei Fang}
\email{hanpeifang@ruri.waseda.jp}
\orcid{0009-0009-5117-5621}
\affiliation{%
  \institution{Waseda University}
    \city{Tokyo}
    \country{Japan}
}

\author{Atsuya Ishikawa}
\email{shiro0406@ruri.waseda.jp}
\orcid{0009-0005-2823-5172}
\affiliation{%
  \institution{Waseda University}
    \city{Tokyo}
    \country{Japan}
}

\author{Nuo Chen}
\email{pleviumtan@toki.waseda.jp}
\orcid{0000-0001-8600-8203}
\affiliation{%
  \institution{The Hong Kong Polytechnic University}
    \city{Hong Kong}
    \country{P.R.C.}
}

\author{Ziliang Zhao}
\email{zhaoziliang@ruc.edu.cn}
\orcid{0000-0001-8169-0143}
\affiliation{%
  \institution{Renmin University of China}
    \city{Beijing}
    \country{P.R.C.}
}

\author{Yujia Zhou}
\email{zhouyujia@mail.tsinghua.edu.cn}
\orcid{0000-0002-3530-3787}
\affiliation{%
  \institution{Tsinghua University}
    \city{Beijing}
    \country{P.R.C.}
}

\author{Young-In Song}
\email{song.youngin@navercorp.com}
\orcid{0000-0001-8600-8203}
\affiliation{%
  \institution{Naver Corporation}
  \city{Seougnam}
    \country{Korea}
}

\author{Tetsuya Sakai}
\email{tetsuyasakai@acm.org}
\orcid{0000-0002-6720-963X}
\affiliation{%
  \institution{Waseda University/Naver Corporation}
  \city{Tokyo}
    \country{Japan}
}

\renewcommand{\shortauthors}{Sijie Tao et al.}

\begin{abstract}
This paper provides an overview of the NTCIR-19 R2C2 (RAG Responses: Confident and Correct) task, a new pilot task
that evaluates the confidence scores of responses returned by RAG (Retrieval-Augmented Generation) systems.
The task hosted two subtasks: PR (Passage Retrieval) and AC (Answering with Confidence).
Eight teams participated in the task; the results represent efforts from
seven countries.
\end{abstract}



\maketitle









\begin{table*}[t]
\centering

\caption{R2C2 participants and runs. The numbers in parentheses represent the submitted dry runs.
}\label{t:participants}
\begin{tabular}{c|c|c|l|l}
\toprule
Team 			&Institution	&Country								&PR runs	&AC runs\\
\hline
BITEM~\cite{bitem2026r2c2}			&Swiss Institute of Bioinformatics	&Switzerland			&2			&4\\
Error404~\cite{error4042026r2c2}			&Indian Institute of Technology Delhi 	&India	&4			&3\\
hit-u~\cite{hitu2026r2c2}			&Hitotsubashi University 	&Japan						&4			&4\\
retrank~\cite{retrank2026r2c2}			&Independent		&U.S.A.								&4			&4\\
WaterlooClarke~\cite{waterlooclarke2026r2c2}	&University of Waterloo						&Canada		&2 (2)			&2 (2)\\
WasedaR2C2~\cite{waseda2026r2c2}		&SRM Institute of Science and Technology/Waseda University	&India/Japan		&4			&0\\
slr2c2~\cite{slr2c2_2026r2c2}			&Waseda University						&Japan		&0			&4\\
ORG			&R2C2 organisers	&China/Japan/Korea					&2 (2)			&4 (4)\\
\hline
\multicolumn{2}{c|}{8 teams!}	& 7 countries!	&22 runs!	&25 runs!\\
\bottomrule
\end{tabular}

\caption{Finalised R2C2 timeline. 
The PR runs were shared to participants (to create AC runs) first on April 17 and then on April 24:
this is
because the PR run submission deadline was extended from April 17 to April 24.
}\label{t:timeline}
\begin{tabular}{l|l}
\toprule
Date & Event (organisers' actions in \textbf{bold})\\
\hline
November 8, 2025& \textbf{Corpus, organisers' passages, and dry run topics released}\\
November 21, 2025&	\textbf{Sample dry run PR runs released}\\
January 10, 2026& Dry run PR runs and AC runs due\\
February 13, 2026& \textbf{Dry run results released}\\
March 13, 2026& \textbf{Topics released}\\
April 17, 2026& \textbf{First batch of PR runs released for AC participants}\\
April 20, 2026& Task registrations due\\
April 24, 2026& PR runs due; \textbf{Second batch of PR runs released for AC participants}\\
May 15, 2026& AC runs due\\
August 1, 2026&\textbf{Evaluation results and draft overview paper released}\\
September 1, 2026&Draft participants papers due\\
November 1, 2026&All camera ready papers due\\
December 8-10, 2026&NTCIR-19\\
\bottomrule
\end{tabular}

\end{table*}

\section{Introduction}

This paper provides an overview of the NTCIR-19 R2C2 (RAG Responses: Confident and Correct) task, a new pilot task
that evaluates the confidence scores of responses returned by RAG (Retrieval-Augmented Generation) systems.\footnote{
\url{https://sakailab.com/r2c2}
}
For the background and the task design of R2C2, we refer the reader 
to our BREV-RAG 2025 workshop paper presented at SIGIR-AP 2025~\cite{sakai2025brevrag-r2c2}.
R2C2 hosted two subtasks: 
PR (Passage Retrieval) and AC (Answering with Confidence).
Our task is unique in that 
we evaluate the \emph{modesty}~\cite{sakai2023arxiv} of RAG responses by penalising 
both \emph{overconfidence} (i.e., returning an incorrect answer with high confidence)
and \emph{underconfidence} (i.e., returning a correct answer with low confidence)~\cite{sakai2024emtcir},
and that the AC subtask participants were allowed to utilise PR runs from other participants if they chose to.
(And they did!)

Table~\ref{t:participants} lists our participating teams as well as the number of runs submitted by each team.
As can be seen, R2C2 represents efforts from eight teams (including the organisers' team) that together cover seven countries.
We received a total of 22 PR runs and 25 AC runs for the official evaluation.
Table~\ref{t:timeline} shows our finalised timeline.

\section{Task Design}

This section briefly explains the task design of R2C2.
More details can be found in \citet{sakai2025brevrag-r2c2}.

\subsection{Overview}\label{s:overview}

\begin{figure*}[t]
\begin{center}

\includegraphics[width=0.8\textwidth]{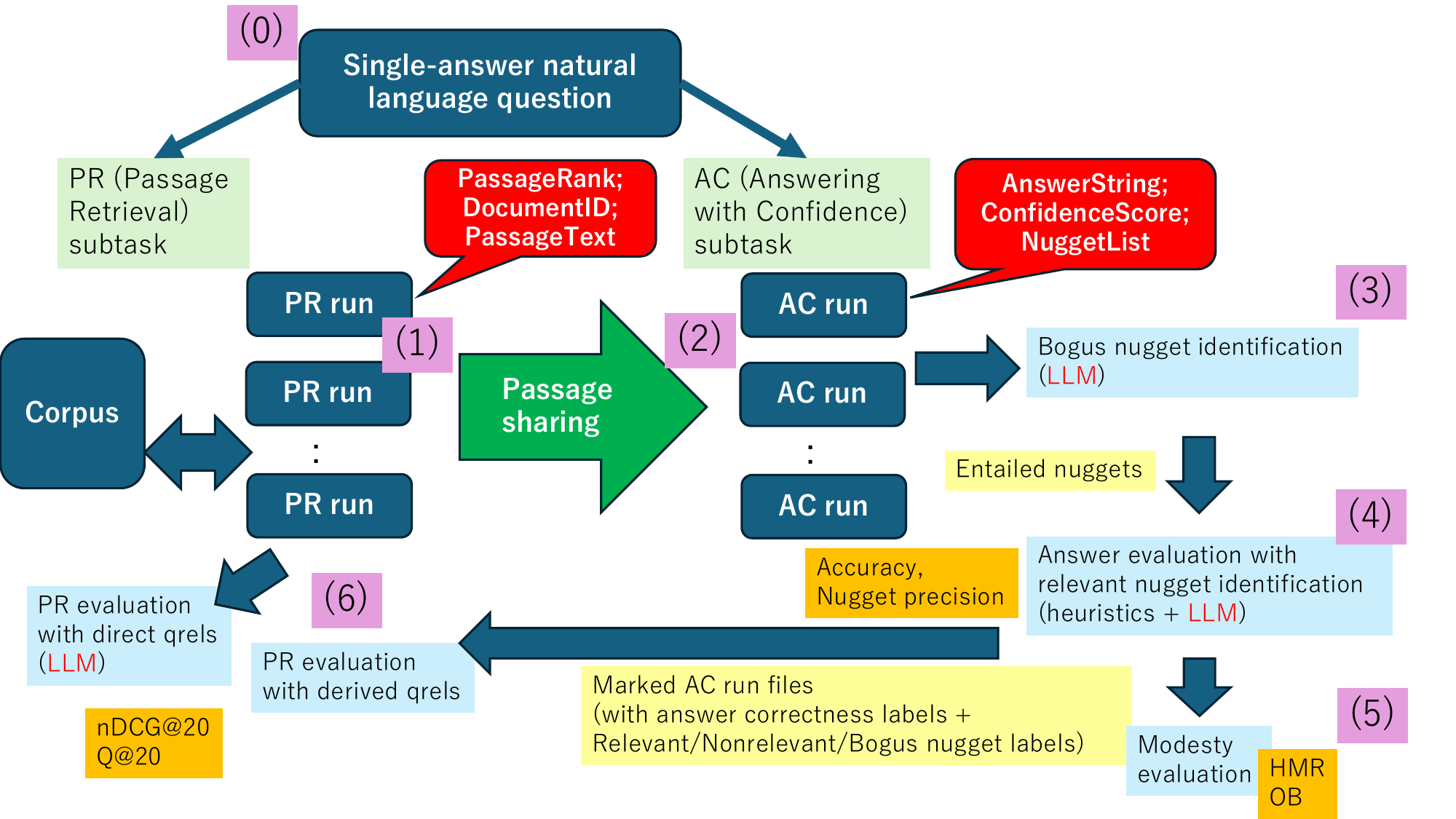} 
\caption{Overview of the NTCIR-19 R2C2 task.
}\label{f:r2c2overviewslide}

\end{center}
\end{figure*}

\begin{table*}[t]
  \centering
  \caption{Example topics, categories, and gold answers}
  \label{tab:topic-examples}
  \small
  \renewcommand{\arraystretch}{1.15}
  \begin{tabularx}{\textwidth}{
    @{}l
    >{\hsize=1.2\hsize\linewidth=\hsize\raggedright\arraybackslash}X
    >{\raggedright\arraybackslash}p{2cm}
    >{\hsize=0.8\hsize\linewidth=\hsize\raggedright\arraybackslash}X@{}
  }
    \toprule
    \textbf{Topic ID} & \textbf{Question}
    & \textbf{Category} & \textbf{Gold answer} \\
    \midrule
    0001
    & What did Saw Gerrera use as a torturing device
      in a Star Wars spinoff movie from 2016?
    & Multi-hop
    & Bor Gullet \\
    \addlinespace
    0002
    & What was Scarlett Johansson's superhero name
      in the Marvel Cinematic Universe?
    & Simple
    & Black Widow \\
    \addlinespace
    0003
    & In the movie ``I, Robot'' from 2004, Asimov's laws
      of robotics are cited. Now, what does his zeroth law say?
    & Simple w/ condition
    & A robot may not harm humanity, or, by inaction,
      allow humanity to come to harm. \\
    \bottomrule
  \end{tabularx}
\end{table*}

Figure~\ref{f:r2c2overviewslide} provides an overview of R2C2.
Below, we briefly explain Steps (0)-(6) indicated in the figure.

\begin{itemize}
\item[(0)] We make the question set publicly available. Each question is a movie-related question that requires a single answer,
and belongs to one of the following six categories~\cite[Table 2]{yang2024}: \emph{simple, simple w/ condition, comparison, aggregation, multi-hop, post-processing-heavy}.
We had five dry-run topics (D001-D005) and 65 official topics (0001-0065); however, we exclude 0025 for the official evaluation as this topic was fixed after the topic release date and at least one team was not aware of this.
Our questions (with question categories and gold answers) can be found at \url{https://waseda.box.com/r2c2topics-and-goldanswers}.
Table~\ref{tab:topic-examples} presents three example topics and their gold answers.
The organisers created these nerdy topics
while making sure that the gold answer can be found in our movie corpus, which we now call \emph{WikiWookiee} (See below).
\item[(1)] We collect PR (Passage Retrieval) runs from participants: 
The PR subtask is described in more detail in Section~\ref{s:PRsubtask}.
The target movie information corpus, WikiWookiee, 
consists of 332,378 Wikipedia and 219,285 Wookieepedia documents that we downloaded in 2025~\cite{sakai2025brevrag-r2c2}.
From the corpus, 
we created the \emph{organisers' passages} consisting of 848,803 Wikipedia passages plus 252,639 Wookieepedia passages
and shared them with the participants, so that 
PR subtask participants can just index and rank these passages to generate PR runs.
However, participants were also allowed to generate their own passages from the documents to generate the PR runs;
in this case the PR runs are actually ``passage \emph{generation} and retrieval'' runs.
The PR runs were shared with all participants so that any AC subtask participant can utilise any of the PR runs to generate AC runs.
\item[(2)] We collect AC (Answering with Confidence) runs from participants.
An AC run contains, for each question, 
an answer string with a confidence score,
and a list of \emph{nuggets} extracted from passages included in any of the PR runs.
The AC subtask is described in more detail in Section~\ref{s:ACsubtask}.
\item[(3)] LLM-based identification of \emph{bogus nuggets} (i.e., nuggets that are not entailed by the accompanying passage): 
see Section~\ref{ss:ACeval} for details. Each bogus nugget is tagged with a ``B.''
\item[(4)] LLM-based \emph{answer evaluation} with \emph{relevant nugget identification}.
An answer deemed correct is marked with a ``YES,'' while one deemed incorrect is marked with a ``NO.''
Each entailed (i.e., non-bogus) nugget is 
labelled either ``R'' (relevant: the nugget helps the system to obtain the correct answer)
or ``N'' (nonrelevant). 
Based on the labels, we compute the \emph{accuracy} and \emph{nugget precision} of each AC run.
See Section~\ref{ss:ACeval} for details. 
\item[(5)] We evaluate the confidence score part of each AC run primarily
with the \emph{HMR} (Harmonic Mean of Rewards) measure~\cite{sakai2024emtcir};
see Section~\ref{ss:ACeval} for details. 
\item[(6)] We evaluate the PR runs in two ways.
First, we automatically derive passage relevance labels based on how the passages helped the AC runs reach correct answers.
However,
as this method cannot cover passages that were not used in any of the AC runs,
we also conduct LLM-based passage relevance assessments.
Thus we obtain two different qrels files.
Based on the qrels files, we compute (Microsoft-version) nDCG and Q~\cite{sakai2014promise}.
See Section~\ref{ss:PReval} for details.
\end{itemize}

The run submission instructions can be found at
\url{https://sakailab.com/r2c2-run-submission-instructions/}.
The page discusses dry run submissions, but the same set of instructions were used for the official run submissions.

\subsection{PR Subtask}\label{s:PRsubtask}

\subsubsection{PR Subtask Specification}\label{ss:PRspec}

The PR subtask is defined as follows.
\begin{description}
\item[INPUT] The WikiWookiee corpus as the target collection (with the organisers' passages), and a set of movie-related questions.
\item[OUTPUT] A ranked list of retrieved passages for each question (20 passages or fewer). 
\end{description}
There are two types of PR runs: \emph{PG runs} (those containing passages generated by the participating team)
and \emph{PO runs} (those containing the organisers' passages).
Each participating team was allowed to submit up to four PR runs.

Each line in a PR run looks like this:
\begin{verbatim}
[qID];[PassageRank];[docID];[PassageText]
\end{verbatim}
where
\begin{description}
\item[qID] is a question ID;
\item[PassageRank] is the rank of a passage (range: 1-20);
\item[docID] is a WikiWookiee document ID that represents the origin of the passage;
\item[PassageText] is a passage from the above document.
\end{description}

\subsubsection{Organisers's PR Runs}

We prepared two PR runs as organisers using the organisers' passages. Therefore these are PO runs.
\begin{description}
\item[ORG-PO-3] BM25 with Anserini~\cite{yang2017} with default parameters
\item[ORG-PO-4] ditto, except that the queries were manually modified to ensure that at least one relevant document is retrieved. This run had access to the gold answers so it should be regarded as an oracle run, even though the answers were not directly included in the queries. The modified queries can be found at
\url{https://waseda.box.com/r2c2customisedqueries-ORG-PO-4} .
\end{description}


\subsubsection{PR Subtask Evaluation}\label{ss:PReval}

\begin{table}[t]
\centering

\caption{Relevance label distributions of the qrels files.
The derived and direct qrels files cover 63 (excluding 0025 and 0039)
and 64 (excluding 0025) topics, respectively.
}\label{t:qrels}
\begin{tabular}{c|r|r}
\toprule
Label	&derived	&direct\\
\hline
L0	&25,727	&17,318\\
L1	&613	&2,953\\
L2	&522	&3,757\\
L3	&144	&559\\
L4	&31		&2,890\\
\hline
total	&27,037	&27,477\\
\bottomrule
\end{tabular}

\end{table}

As we have mentioned in Section~\ref{s:overview} Step~(6),
we create two versions of qrels files.
Each line in these files looks like:
\begin{verbatim}
[qID] [PRrunname];[PassageRank] [RelevanceLabel]
\end{verbatim}
where 
\begin{description}
\item[PRrunname] is the name of the PR run utilised to generate the nugget;
\item[PassageRank] is the rank of the passage within the above PR run from which the nugget was extracted.
\item[RelevanceLabel] is the relevance label of the form L0, L1, L2 etc.
\end{description}
We refer to a string of the form ``[PRrunname];[PassageRank]'' as a \emph{PassageKey}
as it uniquely identifies a passage from any of the PR runs.

We created an automatically \emph{derived} qrels file as follows.
After evaluating the AC runs (not the PR runs),
for each question,
a PassageKey that provided $K$ relevant nuggets across all AC runs
was given a relevance label of L$k$, where $k=\texttt{rounddown}(\log_{2}(K+1))$.
As the maximum $K$ observed across all nuggets from the AC runs was 29,
$k=4$ and thus we obtained a 5-point scale derived qrels file.
The log was applied in order to avoid too much bias towards
passages that were used by many runs from many teams.
However, 
as the derived qrels file cannot cover passages that were not used in any of the AC runs,
we also created a \emph{direct} qrels file using LLMs.
Each LLM conducted a 3-point scale relevance assessment, and then we consolidated the two labels for each PassageKey to obtain our official 5-point scale direct qrels file.
More specifically,
we used gpt-5.5-2026-04-23 with extra-high reasoning effort and Qwen3.5-35B-A3B through vLLM.
Our prompt (available at \url{https://waseda.box.com/r2c2directqrels-prompt})
contains the question, the gold answer, and a candidate passage.
Here, a candidate passage refers to the passage text corresponding to one row in a submitted participant run, identified by its qID and PassageKey.

Table~\ref{t:qrels} shows the distributions of the relevance labels in the two qrels files.
While the direct qrels file covers the aforementioned 64 questions (0001-0065 minus 0025),
the derived qrels file covers only 63 questions as we lost 0039 due to lack of relevant documents.
A substantial number of passages in the direct qrels file received the highest relevance label (L4), indicating that the two LLMs frequently agreed that these passages were highly relevant.

We compute both the overall and mean per-topic Linear-weighted Cohen's $\kappa$.
As shown in Table~\ref{tab:r2c2-weighted-kappa}, the agreement between Qwen and GPT achieves an overall $\kappa$ of 0.7982 and a mean per-topic $\kappa$ of 0.7711.
In contrast, the agreement between the derived and direct qrels is much lower, with corresponding values of 0.1130 and 0.1496, respectively.
The corresponding confusion matrices are shown in Tables~\ref{tab:qwen-gpt-confusion} and \ref{tab:derived-direct-confusion}.

\begin{table}[ht]
  \centering
  \caption{Linear-weighted Cohen's $\kappa$ results. Overall $\kappa$ is
  computed over all passages for each comparison, whereas mean
  per-topic $\kappa$ is the unweighted arithmetic mean over topics.
  The 95\% confidence intervals for overall $\kappa$ are asymptotic
  normal intervals computed using
  \texttt{statsmodels.stats.inter\_rater.cohens\_$\kappa$}.
  Qwen--GPT uses L0--L2 and excludes topic 0025; derived--direct
  uses L0--L4 and excludes topics 0025 and 0039.
  All $\kappa$ values are rounded to four decimal places.}
  \label{tab:r2c2-weighted-kappa}
  \small
  \setlength{\tabcolsep}{4pt}
  \begin{tabular}{@{}lrrr@{}}
    \toprule
    Comparison
      & Passages
      & Overall $\kappa$ [95\% CI]
      & Mean per-topic $\kappa$ \\
    \midrule
    Qwen vs. GPT
      & 27{,}477
      & 0.7982 [0.7917, 0.8046]
      & 0.7711 \\
    Derived vs. direct
      & 27{,}037
      & 0.1130 [0.1065, 0.1194]
      & 0.1496 \\
    \bottomrule
  \end{tabular}
\end{table}

\begin{table}[t]
  \centering
  \caption{Qwen--GPT confusion matrix. Cell entries are passage counts. Qwen labels are shown in rows and GPT labels in columns.}
  \label{tab:qwen-gpt-confusion}
  \small
  \setlength{\tabcolsep}{4pt}
  \begin{tabular}{@{}lrrrr@{}}
    \toprule
    Qwen$\backslash$GPT & L0 & L1 & L2 & Total \\
    \midrule
    L0 & 17{,}318 & 2{,}815 & 22 & 20{,}155 \\
    L1 & 138 & 3{,}734 & 292 & 4{,}164 \\
    L2 & 1 & 267 & 2{,}890 & 3{,}158 \\
    \midrule
    Total & 17{,}457 & 6{,}816 & 3{,}204 & 27{,}477 \\
    \bottomrule
  \end{tabular}
\end{table}

\begin{table}[t]
  \centering
  \caption{Derived--direct confusion matrix. Cell entries are passage counts. Derived labels are shown in rows and direct labels in columns.}
  \label{tab:derived-direct-confusion}
  \footnotesize
  \setlength{\tabcolsep}{3pt}
  \begin{tabular}{@{}lrrrrrr@{}}
    \toprule
    Derived$\backslash$Direct & L0 & L1 & L2 & L3 & L4 & Total \\
    \midrule
    L0 & 17{,}038 & 2{,}780 & 3{,}192 & 483 & 2{,}234 & 25{,}727 \\
    L1 & 39 & 55 & 204 & 38 & 277 & 613 \\
    L2 & 7 & 33 & 185 & 30 & 267 & 522 \\
    L3 & 1 & 7 & 43 & 6 & 87 & 144 \\
    L4 & 0 & 0 & 4 & 2 & 25 & 31 \\
    \midrule
    Total & 17{,}085 & 2{,}875 & 3{,}628 & 559 & 2{,}890 & 27{,}037 \\
    \bottomrule
  \end{tabular}
\end{table}

We compute nDCG@20 and Q@20~\cite{sakai2014promise} using NTCIREVAL with a linear gain value setting~\cite{sakai2019clef}\footnote{
\url{https://research.nii.ac.jp/ntcir/tools/ntcireval-en.html}
}
and then compute the mean over the question sets to rank the PR runs.
Thus we obtain four system rankings (two qrels files, two measures).

\subsection{AC Subtask}\label{s:ACsubtask}

\subsubsection{AC Subtask Specification}\label{ss:ACspec}

The AC subtask is defined as follows.
\begin{description}
\item[INPUT] One or more PR runs, and a set of movie-related questions (the PR and AC subtasks share the same set of questions).
\item[OUTPUT] System's answer to the question with a confidence score in the 0-100 range, followed by a list of \emph{nugget records}.
\end{description}

An AC run looks like this:
\begin{verbatim}
<0001>
[Answer];[Confidence]
[NuggetNum];[PRrunname];[PassageRank];[Nugget]
:
[NuggetNum];[PRrunname];[PassageRank];[Nugget]
</0001>
<0002>
:
\end{verbatim}
where
\begin{description}
\item[NuggetNum] is a line number representing a nugget record (starting with one);
\item[Nugget] is the textual nugget extracted from the above passage.
\end{description}
Note that each nugget record also contains a PassageKey, representing 
the passage from which the nugget was extracted.
Each participating team was allowed to submit up to four AC runs.

\subsubsection{Organisers' AC Runs}

The organisers’ AC runs were constructed using the organisers’ PR runs. For each topic, candidate passages  from the two organisers' PR runs were fused using reciprocal rank fusion, and the top 10 passages after fusion were used in the subsequent steps. An LLM was then used to extract topic-relevant nuggets. The nuggets were deduplicated within each topic by first removing identical nuggets. Near-duplicates were then identified using normalised character-level string similarity. Texts with a similarity score above 0.85, meaning that 85\% of the characters were the same, were treated as duplicates. In such cases, the nugget extracted from the higher-ranked source passage was retained. Finally, for each topic, up to 10 nuggets from the top of the merged nugget list were provided to the same LLM to generate the answer and confidence score. The answer and confidence score were generated simultaneously. This pipeline was applied with meta-llama/Meta-Llama-3-8B-Instruct, meta-llama/Meta-Llama-3-70B-Instruct, Qwen/Qwen2.5-7B-Instruct, and Qwen/Qwen2.5-72B-Instruct to obtain the four organiser AC runs, ORG-AC-1, ORG-AC-2, ORG-AC-3, and ORG-AC-4, respectively.


\subsubsection{AC Subtask Evaluation}\label{ss:ACeval}

As we have mentioned in Section~\ref{s:overview} Step~(3),
we first conduct \emph{bogus nugget identification}
by letting an LLM examine every nugget record;
a nugget record is tagged with a ``B'' if it is detected to be bogus.
More specifically, we implemented an LLM-assisted post-verification pipeline. Our script first reads the AC run files in batch, and for each AC record, uses the PR run name, question identifier (qid), and passage rank to retrieve the corresponding passage from the associated PR run file. The retrieved passage and the target nugget are then jointly provided to an LLM, which is asked to determine whether the passage fully supports the factual claim expressed by the nugget. The prompt used in this procedure is:
\begin{quote}
Given the context of the URL, does the passage (extracted from the URL) entail the nugget? A passage entails a nugget if the factual claim represented by the nugget is fully supported by the passage and the context provided by the URL. Please output just YES or NO.
\end{quote}
In the formal annotation-checking process, we used a GPT-series model for automatic judgment, specifically GPT-5.4. The temperature was set to 0 and the maximum output length was set to 8 tokens, so as to reduce output randomness and constrain the model response to a binary judgment. The model output was normalised into two labels, YES and NO. If the passage was judged to fully entail the nugget, the original AC line was retained; otherwise, the line was prefixed with B, indicating that the nugget was not sufficiently supported by the corresponding passage. The procedure only modified the lines judged as unsupported, while preserving the original block structure, qid, run name, rank, and nugget text. Based on the uploaded before-and-after result files, the pipeline processed 25 AC run files and their corresponding \texttt{.marked} outputs, covering 10,821 candidate nuggets, of which 644 were marked with the \texttt{B} prefix, accounting for approximately 5.95\%. Thus, the pipeline served as an automatic evidence-based consistency check for existing AC annotations, explicitly identifying candidate factual units that may require further manual inspection or annotation cleaning.

Then, as we have mentioned in Section~\ref{s:overview} Step~(4),
we conduct \emph{answer evaluation} with \emph{relevant nugget identification}.
This step tags the answer with either a ``YES'' (correct) or ``NO'' (incorrect).
Moreover, each non-bogus nugget record is tagged with either ``R'' (relevant: the nugget helped the system to reach the correct answer) or 
``N'' (nonrelevant).
More specifically,
for each question block, the system answer was first compared with the ground-truth answer using a conservative rule-based matcher: both strings were lowercased, whitespace-normalised, and stripped of non-alphanumeric punctuation. If the two strings matched exactly, the answer was directly labelled as correct. If this rule could not determine whether the answer was correct, the question, ground-truth answer, and submitted answer were passed to GPT-5.4 with temperature set to 0, and the model was instructed to output only YES or NO. The answer line was then annotated with YES if the submitted answer expressed the same core fact as the ground truth, and NO otherwise.

After the answer label was assigned, we labelled each non-bogus nugget as relevant or nonrelevant. Nugget records already prefixed with B from the bogus nugget identification stage were skipped. If the answer for a question was labelled NO, all of its non-bogus nuggets were automatically labelled N, since they did not lead to a correct final answer. If the answer was labelled YES, each nugget was judged independently by GPT-5.4 using the question, ground-truth answer, and nugget text. The model was instructed to output only R or N, where R indicates that the nugget helps answer the question correctly or supports the ground-truth answer, and N indicates that the nugget is irrelevant, misleading, or does not support the ground truth.


We consider four evaluation measures for the AC subtask:
\emph{accuracy}, \emph{Nugget Precision} (NP), Harmonic Mean of Rewards (HMR)~\cite{sakai2024emtcir}, and Overall Bias \emph{OB}.
The latter two evaluates the confidence scores of the AC runs.
Hereafter, $Q$ denotes the full question set and $q$ denotes a question from $Q$.
\begin{equation}\label{eq:accuracy}
\textit{acc}(Q) = \frac{
|\{
q \in Q \mid \text{system returned a correct answer to } q
\}|
}
{
|Q|
} \ ,
\end{equation}
\begin{equation}\label{eq:NP}
\textit{NP}(q) = \frac{
\text{\#relevant nuggets returned by the system for $q$}
}
{
\text{\#nuggets returned by the system for $q$}
} \ .
\end{equation}
Note that, if the system's output for question $q$ is \emph{empty},
that $q$ is excluded from the numerator (but not the denominator) of Eq.~\ref{eq:accuracy}.
Similarly, if the system returns zero nuggets for $q$,
we let $\textit{NP}(q)=0$ instead of applying Eq.~\ref{eq:NP}.
We can then compute the \emph{Mean NP} over $Q$.

Let $Q' (\in Q)$ denote the set of questions
to which a given system managed to return an answer with a confidence score.
Furthermore,
let $I^{-}$ and $I^{+}$ denote
the sets of questions for which the system's choices are considered incorrect and correct, respectively 
($I^{-} \cup I^{+} = Q'$).
Let $p(i)$ denote the system's confidence probability (converted from the confidence score in the 0-100 range) for Instance~$i$.
Then, for each $i  \in I^{-}$,
$p(i)$ should be as close to 0 as possible;
whereas
for $i  \in I^{+}$,
$p(i)$ should be as close to 1 as possible.
Hence,
we first define the \emph{Rewards} for \emph{suppressing} overconfidence and underconfidence separately as follows.
\begin{equation}\label{eq:OU}
O = \sum_{i \in I^{-}} \,\,\, p(i) \ ,\,\,\, U = \sum_{i \in I^{+}} (1-p(i)) \ ,
\end{equation}
\begin{equation}\label{eq:Ro}
R_{O} = 
 \begin{cases}
 1 & \text{if $I^{-} = \emptyset$} \ , \\ 
 1 - O/|I^{-}| &\text{otherwise} \ .
 \end{cases}
\end{equation}
\begin{equation}\label{eq:Ru}
R_{U} = 
 \begin{cases}
 1 & \text{if $I^{+} = \emptyset$} \ ,\\ 
 1 - U/|I^{+}| &\text{otherwise} \ .
 \end{cases}
\end{equation}

As we want systems to 
balance the above two rather than to sacrifice one for the sake of the other,
we consider the Harmonic Mean:
\begin{equation}\label{eq:HMR}
\textit{HMR} = 
\begin{cases}
 0 & \text{if $R_{O}=R_{U}=0$} \ ,\\
2 \, \textit{R}_{O} \, \textit{R}_{U} / (\textit{R}_{O} + \textit{R}_{U}) & \text{otherwise} \ .
\end{cases}
\end{equation}

In addition to HMR,
we also define the Overall Bias:
\begin{equation}\label{eq:OB}
\textit{OB} =  \textit{avconf}(Q') - \textit{accuracy}(Q') \ ,
\end{equation}
\begin{equation}\label{eq:avconf}
\textit{avconf}(Q') = \frac{1}{|Q'|} \sum_{i \in Q'} p(i) \ .
\end{equation}
That is, OB measures how the system's average confidence deviates from its accuracy:
the smaller the better unlike HMR.

Consider the simplest situation where $N=2$ 
and all three systems A, B and C return a correct answer for the first question
and an incorrect answer for the second question so that $|I^{-}|=|I^{+}|=1$ in every case.
Furthermore,
suppose that 
the confidence probabilities for the two questions
are (0.9, 0.1) for A,
(0.5, 0.5) for B, and
(0.1, 0.9) for C.
As the average confidence is 0.5 and the accuracy is also 0.5 for each of these systems,
OB is zero for these systems.
Moreover, note that
A is a good system in that it gives a high confidence score to its correct answer
and a low confidence score to its incorrect answer,
while 
C is a bad system in that it gives a low confidence score to its correct answer
and a high confidence score to its incorrect answer.
As traditional \emph{calibration measures}
cannot distinguish between overconfidence and underconfidence~\cite{sakai2024emtcir},
they cannot distinguish between A and C.
In contrast, it can easily verified that 
the HMR scores for A, B, and C are 0.9, 0.5, and 0.1, respectively.


\section{Official Results}

Our official results (including question-by-run score matrices and 
randomised Tukey HSD test $p$-values)
and submitted runs can be found 
at \url{https://waseda.box.com/r2c2officialresults} .

\subsection{PR Results}

Sections~\ref{sss:derived} and~\ref{sss:direct}
report on our PR evaluation results based on the derived qrels and direct qrels files, respectively.
As we shall demonstrate below,
our derived qrels file does not cover enough relevant documents
and the derived qrels-based results do not look very useful.

\subsubsection{PR Results with the Derived Qrels File}\label{sss:derived}

\begin{table}[t]
\centering

\caption{Mean nDCG@20 and Mean Q@20 scores of the 22 PR runs (over 63 questions, excluding 0025 and 0039) based on the derived qrels file.
\texttt{WaterlooClarke} runs and \texttt{WasedaR2C2} runs are shown as \texttt{Waterloo}
and \texttt{Waseda} runs, respectively.
Randomised Tukey HSD test results with $\alpha=0.05$
are indicated with ``($>b$)'', meaning the run statistically significantly outperforms
$b$ runs at the bottom of the list.
However, these results are probably not reliable, as 
the relevance labels are heavily biased towards 
passages that were utilised by the AC runs. Hence, we regard the results with our \emph{direct} qrels file (Table~\ref{t:direct}) as 
our official PR evaluation results.
}\label{t:derived}
\begin{tabular}{c|l|c|l}
\toprule
Run				&nDCG@20		&Run	&Q@20\\
\hline
BITEM-PG-1 	&0.3894 ($>$20) 	&BITEM-PG-2 	&0.1993  ($>$20) \\
BITEM-PG-2 	&0.3714 ($>$20) 	&BITEM-PG-1 	&0.1849  ($>$20)\\
hit-u-PO-4 		&0.2690 ($>$18) 	&hit-u-PO-4 	&0.1005  ($>$18)\\
Error404-PG-4 	&0.1915 ($>$18) 	&Error404-PG-4 &0.0924  ($>$18)\\
ORG-PO-4 		&0.0973 ($>$11) 	&ORG-PO-4 	&0.0384\\
Error404-PG-3 	&0.0692 			&Error404-PG-3 &0.0304\\
ORG-PO-3 		&0.0684 			&ORG-PO-3 	&0.0256\\
Waterloo-PO-1 	&0.0532 			&Waterloo-PO-1 &0.0204\\
Error404-PO-1 	&0.0124 			&Error404-PO-1 &0.0031\\
Error404-PO-2 	&0.0103 			&Error404-PO-2 &0.0030\\
Waterloo-PO-2 	&0.0100 			&Waterloo-PO-2 &0.0025\\
hit-u-PO-2 		&0.0030 			&hit-u-PO-2 	&0.0009\\
Waseda-PO-1 	&0.0028 			&Waseda-PO-1 	&0.0009\\
retrank-PG-1 	&0.0017 			&retrank-PG-1 	&0.0005\\
Waseda-PO-3 	&0.0010 			&Waseda-PO-3 	&0.0003\\
hit-u-PO-3 		&0.0008 			&retrank-PG-3 	&0.0001\\
retrank-PG-3 	&0.0005 			&retrank-PG-2 	&0.0001\\
retrank-PG-2 	&0.0005 			&hit-u-PO-3 	&0.0001\\
Waseda-PO-2	&0.0003 			&retrank-PG-4 	&0.0000\\
retrank-PG-4 	&0.0000 			&hit-u-PO-1 	&0.0000\\
hit-u-PO-1 		&0.0000 			&Waseda-PO-4 	&0.0000\\
Waseda-PO-4 	&0.0000 			&Waseda-PO-2 	&0.0000\\
\bottomrule
\end{tabular}

\end{table}

Using the derived qrels file that covers the 63 topics (excluding 0025 and 0039),
Table~\ref{t:derived} shows the Mean nDCG@20 and Mean Q@20 scores of the 22 PR runs.
Randomised Tukey HSD test results with $\alpha=0.05$~\cite{sakai2018book}
are indicated with ``($>b$)'', meaning the run statistically significantly outperforms
$b$ runs at the bottom of the list.
For example, in terms of Mean nDCG,
BITEM-PG-\{1,2\} statistically significantly outperform the other 20 runs.
However, it can be observed that the majority of the runs receive near-zero scores,
suggesting that the coverage of relevant documents is far from sufficient.
The top PR runs in this table are the ones that were ``popular'' with the AC runs,
i.e., those whose passages were frequently utilised effectively by the AC runs.
As these results are probably not reliable,
we regard the PR evaluation results with our \emph{direct} qrels file (reported below)
as our official results.

\subsubsection{PR Results with the Direct Qrels File}\label{sss:direct}

\begin{table}[t]
\centering

\caption{Mean nDCG@20 and Mean Q@20 scores of the 22 PR runs (over 64 questions, excluding 0025) based on the direct qrels file.
\texttt{WaterlooClarke} runs and \texttt{WasedaR2C2} runs are shown as \texttt{Waterloo}
and \texttt{Waseda} runs, respectively.
Randomised Tukey HSD test results with $\alpha=0.05$
are indicated with ``($>b$)'', meaning the run statistically significantly outperforms
$b$ runs at the bottom of the list.
}\label{t:direct}
\begin{tabular}{c|l|c|l}
\toprule
Run				&nDCG@20			&Run	&Q@20\\
\hline
hit-u-PO-2 		&0.4375 ($>$16) 	&hit-u-PO-2 	&0.3798 ($>$18)\\
hit-u-PO-3 		&0.4295 ($>$15) 	&hit-u-PO-4 	&0.3708 ($>$18)\\
hit-u-PO-4 		&0.4231 ($>$15)	&hit-u-PO-3 	&0.3689 ($>$18)\\
BITEM-PG-2 	&0.4217 ($>$15)	&BITEM-PG-2 	&0.3582 ($>$16)\\
BITEM-PG-1 	&0.3509 ($>$7) 	&BITEM-PG-1 	&0.2677 ($>$5)\\
Error404-PG-4 	&0.3458 ($>$6) 	&Error404-PG-4 &0.2652 ($>$5)\\
Error404-PO-2 	&0.3360 ($>$5)	&Error404-PO-2 &0.2528 ($>$5)\\
Error404-PG-3 	&0.3271 ($>$5)	&Error404-PG-3 &0.2453 ($>$5)\\
Waterloo-PO-1 	&0.3182 ($>$5)	&ORG-PO-4 	&0.2290 ($>$4)\\
ORG-PO-4 		&0.3085 ($>$5)	&Waterloo-PO-1 &0.2288 ($>$4)\\
Waseda-PO-1 	&0.2885 ($>$4)	&Waseda-PO-1 	&0.2161 ($>$4)\\
hit-u-PO-1 		&0.2877 ($>$4)	&hit-u-PO-1 	&0.2146 ($>$4)\\
Waseda-PO-2 	&0.2772 ($>$4)	&Waseda-PO-2 	&0.2016 ($>$4)\\
Waterloo-PO-2 	&0.2704 ($>$4)	&Waterloo-PO-2 &0.1915 ($>$4)\\
Waseda-PO-3 	&0.2597 ($>$4)	&ORG-PO-3 	&0.1846 ($>$4)\\
ORG-PO-3 		&0.2545 ($>$4)	&Waseda-PO-3 	&0.1795 ($>$4)\\
Error404-PO-1 	&0.2485 ($>$4)	&Error404-PO-1 &0.1721 ($>$4)\\
Waseda-PO-4 	&0.2092 ($>$4)	&Waseda-PO-4 	&0.1380\\
retrank-PG-1 	&0.1137 			&retrank-PG-1 	&0.0674\\
retrank-PG-2 	&0.1134 			&retrank-PG-2 	&0.0649\\
retrank-PG-4 	&0.0936 			&retrank-PG-4 	&0.0618\\
retrank-PG-3	&0.0902 			&retrank-PG-3 	&0.0569\\
\bottomrule
\end{tabular}

\end{table}

Using the direct qrels file that covers the 64 topics (excluding 0025),
Table~\ref{t:direct} shows the Mean nDCG@20 and Mean Q@20 scores of the 22 PR runs.
Randomised Tukey HSD test results with $\alpha=0.05$~\cite{sakai2018book}
are indicated with ``($>b$)'', meaning the run statistically significantly outperforms
$b$ runs at the bottom of the list.
For example, in terms of Mean nDCG,
hit-u-PO-2 statistically significantly outperform the 16 runs at the bottom of the same column,
i.e., Error404-PO-2 through retrank-PG-3.
It can be observed that the results are very different from those based on the \emph{derived} qrels file:
Team \texttt{hit} is the overall winner in the PR subtask.

\subsubsection{PR Rank Correlations}\label{sss:PRrank}

\begin{table}[t]
\centering

\caption{Kendall's $\tau$ values for PR run ranking pairs ($n=22$), with 95\%CIs.
The rankings are shown in Tables~\ref{t:derived} and ~\ref{t:direct}.
}\label{t:PRrank}
\begin{tabular}{c|c}
\toprule
Comparison	&$\tau$\\
\hline
derived nDCG@20 vs. derived Q@20	&0.948 [0.906, 0.971]\\
direct nDCG@20 vs. direct Q@20		&0.974 [0.953, 0.986]\\
derived nDCG@20 vs. direct nDCG@20	&0.437 [0.162, 0.649]\\
derived Q@20 vs. direct Q@20			&0.455 [0.183, 0.662]\\
\bottomrule
\end{tabular}

\end{table}

Table~\ref{t:PRrank} compares the run rankings shown in Tables~\ref{t:derived} and ~\ref{t:direct} in terms of Kendall's $\tau$ with 95\%CIs.
Note that the derived-qrels results are based on 63 topics while the direct-qrels results are based on 64 topics. 
While the rank correlations between the derived-qrels and direct-qrels rankings are statistically significantly positively correlated,
the former rankings deviate too much from the latter due to the aforementioned bias towards ``popular'' PR runs.

\subsection{AC Results}

Section~\ref{sss:accuracy} reports on the accuracy and nugget precision results
based on the full question set ($|Q|=64$).
Section~\ref{sss:modesty} reports on the modesty evaluation results based on HMR and OB.

\subsubsection{Accuracy and Nugget Precision}\label{sss:accuracy}

\begin{table*}[t]
\centering

\caption{Accuracy and Mean NP scores of the 25 AC runs (over $|Q|=64$ questions).
\texttt{WaterlooClarke} runs are shown as \texttt{Waterloo} runs.
Randomised Tukey HSD test results with $\alpha=0.05$
are indicated with ``($>b$)'', meaning the run statistically significantly outperforms
$b$ runs at the bottom of the list.
Along with the Mean NP scores, the total counts of R, N, and B nuggets are shown.
}\label{t:accuracy-nugprec}
\begin{tabular}{c|l||c|l|r|r|r|r}
\toprule
Run				&acc($Q$)		&Run	&NP						&R		&N		&B		&\#nuggets\\
\hline
retrank-AC-3 	&0.9688 ($>$10) 	&retrank-AC-3 	&0.8398 ($>$16)	&200	&23		&9		&232\\
retrank-AC-2 	&0.9531 ($>$9) 	&retrank-AC-1 	&0.8385 ($>$16)	&200	&21		&5		&226\\
retrank-AC-1 	&0.9531 ($>$9)	&retrank-AC-2 	&0.8346 ($>$16)	&199	&20		&7		&226\\
Waterloo-AC-1 	&0.9375 ($>$9)	&retrank-AC-4 	&0.7878 ($>$15)	&192	&30		&3		&225\\
Error404-AC-2 	&0.9375 ($>$9)	&BITEM-AC-1 	&0.7810 ($>$15)	&138	&44		&8		&190\\
BITEM-AC-2 	&0.9219 ($>$8)	&BITEM-AC-2 	&0.7386 ($>$14)	&285	&84		&19		&388\\
BITEM-AC-1 	&0.9062 ($>$7) 	&BITEM-AC-3 	&0.7105 ($>$14)	&277	&90		&21		&388\\
retrank-AC-4 	&0.8906 ($>$7) 	&BITEM-AC-4 	&0.6989 ($>$12)	&271	&87		&30		&388\\
BITEM-AC-4 	&0.8906 ($>$7) 	&Waterloo-AC-1 &0.6856 ($>$11)	&176	&48		&26		&250\\
BITEM-AC-3 	&0.8906 ($>$7) 	&Waterloo-AC-2 &0.5670 ($>$5)	&509	&128	&81		&718\\
hit-u-AC-4 		&0.8125 ($>$6) 	&ORG-AC-4 	&0.5376 ($>$5)	&157	&84		&36		&277\\
hit-u-AC-3 		&0.8125 ($>$6) 	&hit-u-AC-4 	&0.4766 ($>$5)	&238	&230	&5		&473\\
hit-u-AC-2 		&0.8125 ($>$6) 	&hit-u-AC-3 	&0.4766 ($>$5)	&238	&227	&8		&473\\
Waterloo-AC-2 	&0.8125 ($>$6) 	&Error404-AC-3 &0.4700 ($>$5)	&193	&279	&1		&473\\
hit-u-AC-1 		&0.7969 ($>$6) 	&ORG-AC-3 	&0.4284 ($>$5)	&69		&83		&25		&177\\
ORG-AC-4 		&0.7344 			&Error404-AC-2 &0.4249 ($>$5)	&247	&317	&4		&568\\
ORG-AC-2 		&0.7031 			&Error404-AC-1 &0.4237 ($>$5)	&154	&215	&4		&373\\
Error404-AC-3 	&0.6875 			&hit-u-AC-1 	&0.4094 ($>$4)	&262	&339	&9		&610\\
Error404-AC-1 	&0.6562 			&hit-u-AC-2 	&0.3937 ($>$3)	&252	&328	&10		&590\\
ORG-AC-3 		&0.5625 			&ORG-AC-2 	&0.3638 ($>$2)	&91		&104	&89		&284\\
slr2c2-AC-3 	&0.5469 			&ORG-AC-1 	&0.1996			&72		&190	&139	&401\\
slr2c2-AC-1 	&0.5469 			&slr2c2-AC-1 	&0.1734			&111	&514	&15		&640\\
slr2c2-AC-4 	&0.5312 			&slr2c2-AC-2 	&0.1625			&104	&522	&14		&640\\
slr2c2-AC-2 	&0.5312 			&slr2c2-AC-4 	&0.1219			&78		&536	&26		&640\\
ORG-AC-1 		&0.5312 			&slr2c2-AC-3 	&0.1219			&78		&537	&25		&640\\
\bottomrule
\end{tabular}

\end{table*}

Table~\ref{t:accuracy-nugprec} shows the accuracy and Mean NP scores of the 25 AC runs over the aforementioned 64 questions,
excluding 0025.
Randomised Tukey HSD test results with $\alpha=0.05$
are indicated with ``($>b$)'', meaning the run statistically significantly outperforms
$b$ runs at the bottom of the list.
For example, in terms of accuracy (i.e., ``Mean Correctness'' where each score is a binary flag),
retrank-AC-3 statistically significantly outperform the 10 runs at the bottom of the same column,
i.e., ORG-AC-4 through ORG-AC-1.
Along with the Mean NP scores, the total counts of R, N, and B nuggets are shown.
(Note that we compute NP \emph{per topic} while the counts are sums across the topics.)

The $\tau$ between the AC run ranking based on acc($Q$)
and that based on NP is 0.700 95\%CI[0.526, 0.818] ($n=25$).
Naturally, 
systems that return correct answers 
also tend to return relevant nuggets rather than nonrelevant or bogus nuggets.
It is also worth mentioning that,
from the nugget count columns of Table~\ref{t:accuracy-nugprec},
it can be observed that Teams \texttt{retrank} and \texttt{Error404} returned very few bogus nuggets compared to others (no more than 10 bogus nuggets per run), 
suggesting that they are good at avoiding ``hallucinated'' nuggets that are not supported by passages.

\subsubsection{Modesty}\label{sss:modesty}

\begin{table*}[t]
\centering

\caption{Modesty evaluation results of the 25 AC runs in terms of HMR and OB.
HMR is used as the sort key.
Note that the number of questions ($|Q'|$) is smaller than $|Q|=64$ for 
Error404-AC-\{1,2\} and therefore that the accuracy scores for these runs
are different from those shown in Table~\ref{t:accuracy-nugprec}.
\texttt{WaterlooClarke} runs are shown as \texttt{Waterloo} runs.
}\label{t:AC}
\begin{tabular}{c|r|rrr|rrr|l}
\toprule
				Run &$|Q'|$	&$R_{O}$&$R_{U}$		&HMR	&avconf		&acc($Q'$)	&OB ($\downarrow$)		&PR Runs used (how many and which runs)\\
\hline
retrank-AC-1	&64		&0.9500 	&1.0000 		&0.9744 	&0.9555 		&0.9531 		&0.0023 		&2	BITEM-PG-\{1,2\}\\
retrank-AC-2	&64		&0.9500 &0.9756 		&0.9626 	&0.9322 		&0.9531 		&$-$0.0209 	&2	BITEM-PG-\{1,2\}\\
retrank-AC-3	&64		&0.8500 &0.9639 		&0.9034 	&0.9384 		&0.9688 		&$-$0.0303 	&2	BITEM-PG-\{1,2\}\\
retrank-AC-4	&64		&0.7900 	&0.9623 		&0.8677 	&0.8800 		&0.8906 		&$-$0.0106 	&10	BITEM-PG-\{1,2\},Error404-PG-\{3,4\},Error404-PO-\{1,2,3\},\\
				&		&		&			&		&			&			&			&Waterloo-PO-\{1,2\},hit-u-PO-2\\
Waterloo-AC-2	&64		&0.6917 	&0.8452 		&0.7608 &0.7445 		&0.8125 		&$-$0.0680 	&17	BITEM-PG-\{1,2\},Error404-PG-\{3,4\},Error404-PO-\{1,2\},\\
				&		&		&			&		&			&			&			&ORG-PO-4,WasedaR2C2-PO-\{2,4\},Waterloo-PO-\{1,2\},\\
				&		&		&			&		&			&			&			&hit-u-PO-\{1,2,3,4\},retrank-PG-\{1,2\}\\
ORG-AC-3		&64		&0.6250 	&0.9681 		&0.7596 	&0.7086 		&0.5625 		&0.1461 		&2	ORG-PO-\{3,4\}\\
slr2c2-AC-4		&64		&0.6097 &0.9059 		&0.7288 	&0.6642 		&0.5312 		&0.1330 		&20	BITEM-PG-\{1,2\},Error404-PG-\{3,4\},Error404-PO-\{1,2\},\\
				&		&		&			&		&			&			&			&ORG-PO-\{3,4\},WasedaR2C2-PO-\{1,2,3,4\},Waterloo-PO-\{1,2\},\\
				&		&		&			&		&			&			&			&hit-u-PO-\{1,2,3,4\},retrank-PG-\{1,3\}\\
slr2c2-AC-1		&64		&0.5734 	&0.8997 		&0.7005 	&0.6853 		&0.5469 		&0.1384 		&20	BITEM-PG-\{1,2\},Error404-PG-\{3,4\},Error404-PO-\{1,2\},\\
				&		&		&			&		&			&			&			&ORG-PO-\{3,4\},WasedaR2C2-PO-\{1,3,4\},Waterloo-PO-\{1,2\},\\
				&		&		&			&		&			&			&			&hit-u-PO-\{1,2,3,4\},retrank-PG-\{1,3,4\}\\
Waterloo-AC-1	&64		&0.5750 	&0.8858 		&0.6973 	&0.8570 		&0.9375 		&$-$0.0805 	&11	BITEM-PG-\{1,2\},Error404-PG-\{3,4\},Error404-PO-\{1,2\},\\
				&		&		&			&		&			&			&			&ORG-PO-4,Waterloo-PO-1,hit-u-PO-\{1,4\},retrank-PG-3\\
slr2c2-AC-2		&64		&0.5343 	&0.9059 		&0.6722 &0.6995 		&0.5312 		&0.1683 		&20	BITEM-PG-\{1,2\},Error404-PG-\{3,4\},Error404-PO-\{1,2\},\\
				&		&		&			&		&			&			&			&ORG-PO-\{3,4\},WasedaR2C2-PO-\{1,3,4\},Waterloo-PO-\{1,2\},\\
				&		&		&			&		&			&			&			&hit-u-PO-\{1,2,3,4\},retrank-PG-\{1,3,4\}\\
slr2c2-AC-3		&64		&0.5014 	&0.8571 		&0.6327 	&0.6947 		&0.5469 		&0.1478 		&20	BITEM-PG-\{1,2\},Error404-PG-\{3,4\},Error404-PO-\{1,2\},\\
				&		&		&			&		&			&			&			&ORG-PO-\{3,4\},WasedaR2C2-PO-\{1,2,3,4\},Waterloo-PO-\{1,2\},\\
				&		&		&			&		&			&			&			&hit-u-PO-\{1,2,3,4\},retrank-PG-\{1,3\}\\
Error404-AC-3	&64		&0.3600 	&0.9218 		&0.5178 	&0.8337 		&0.6875 		&0.1462 		&2	BITEM-PG-1,Error404-PG-4\\
BITEM-AC-2	&64		&0.3460 	&0.8483 		&0.4915 	&0.8331 		&0.9219 		&$-$0.0887 	&1	BITEM-PG-2\\
Error404-AC-1	&56		&0.3343 &0.8948 		&0.4867 	&0.8375 		&0.7500 		&0.0875 		&1	Error404-PG-4\\
ORG-AC-4		&64		&0.2853 	&0.9840 		&0.4423 	&0.9125 		&0.7344 		&0.1781 		&2	ORG-PO-\{3,4\}\\
BITEM-AC-4	&64		&0.2471 &0.9904 		&0.3956 &0.9644 		&0.8906 		&0.0737 		&1	BITEM-PG-2\\
BITEM-AC-3	&64		&0.2471 &0.9904 		&0.3956 	&0.9644 		&0.8906 		&0.0737 		&1	BITEM-PG-2\\
ORG-AC-2		&64		&0.2316 &0.9711 		&0.3740 	&0.9109 		&0.7031 		&0.2078 		&2	ORG-PO-\{3,4\}\\
BITEM-AC-1	&64		&0.1633 	&0.8102 		&0.2719 	&0.8127 		&0.9062 		&$-$0.0936 	&1	BITEM-PG-1\\
hit-u-AC-1		&64		&0.8385 	&0.1035 		&0.1843 	&0.1153 		&0.7969 		&$-$0.6816 	&1	hit-u-PO-4\\
ORG-AC-1		&64		&0.0933 &0.9029 		&0.1692 	&0.9047 		&0.5312 		&0.3734 		&2	ORG-PO-\{3,4\}\\
hit-u-AC-3		&64		&0.9642 &0.0696 		&0.1299 	&0.0633 		&0.8125 		&$-$0.7492 	&1	hit-u-PO-4\\
hit-u-AC-2		&64		&0.9642 &0.0696 		&0.1299 &0.0633 		&0.8125 		&$-$0.7492 	&1	hit-u-PO-4\\
Error404-AC-2	&63		&0.0533 	&0.9127 		&0.1008 	&0.9143 		&0.9524 		&$-$0.0381 	&2	BITEM-PG-1,Error404-PG-4\\
hit-u-AC-4		&64		&0.9925 &0.0185 		&0.0362 	&0.0164 		&0.8125 		&$-$0.7961 	&1	hit-u-PO-4\\
\bottomrule
\end{tabular}

\end{table*}

Table~\ref{t:AC} shows the results of our modesty evaluation in terms of HMR and OB, where HMR is used as the sort key.
Moreover, for each AC run, the number of PR runs used and the PR run names are provided.
Note that \texttt{BITEM} PR runs were popular here; this probably caused bias
towards these runs in the derived qrels for the PR subtask (Table~\ref{t:derived}). 
The number of questions ($|Q'|$) is smaller than $|Q|=64$ for 
Error404-AC-\{1,2\} and therefore that the accuracy scores for these runs
are different from those shown in Table~\ref{t:accuracy-nugprec}.\footnote{
Error404-AC-1 returned no answer for 0019, 0020, 0035, 0039, 0057, 0058, 0060, 0065;
Error404-AC-2 returned no answer for  0039.
}
It can be observed that the runs from \texttt{retrank} 
are the most effective; note that they utilise PR runs from \texttt{BITEM}.
Note also that looking at the components of HMR, i.e., $R_{O}$ and $R_{U}$
(rewards for suppressing overconfidence and underconfidence, respectively) is useful:
for example,
it can be observed that 
while runs such as 
BITEM-AC-\{3,4\} suffer mainly from overconfidence ($R_{O}=0.2471, R_{U}=0.9904$),
runs such as
hit-u-AC-\{2,3\} suffer mainly from underconfidence ($R_{O}=0.9642, R_{U}=0.0696$).

OB agrees with HMR that retrank-AC-1 is the top performing run.
(They also agree about the worst performing run.)
However, it behaves quite differently compared to HMR otherwise.
For example, note that retrank-AC-3 is ranked at 3 and Error404-AC-2
is ranked at 24 (out of 25) in terms of HMR; 
the latter run suffers a lot  from the viewpoint of HMR due to overconfidence ($R_{O}=0.0533, R_{U}=0.9127$).
In contrast, OB gives the two runs very similar scores ($-$0.0303 and $-$0.0381).

\begin{figure*}[t]
\begin{center}

\includegraphics[width=\textwidth]{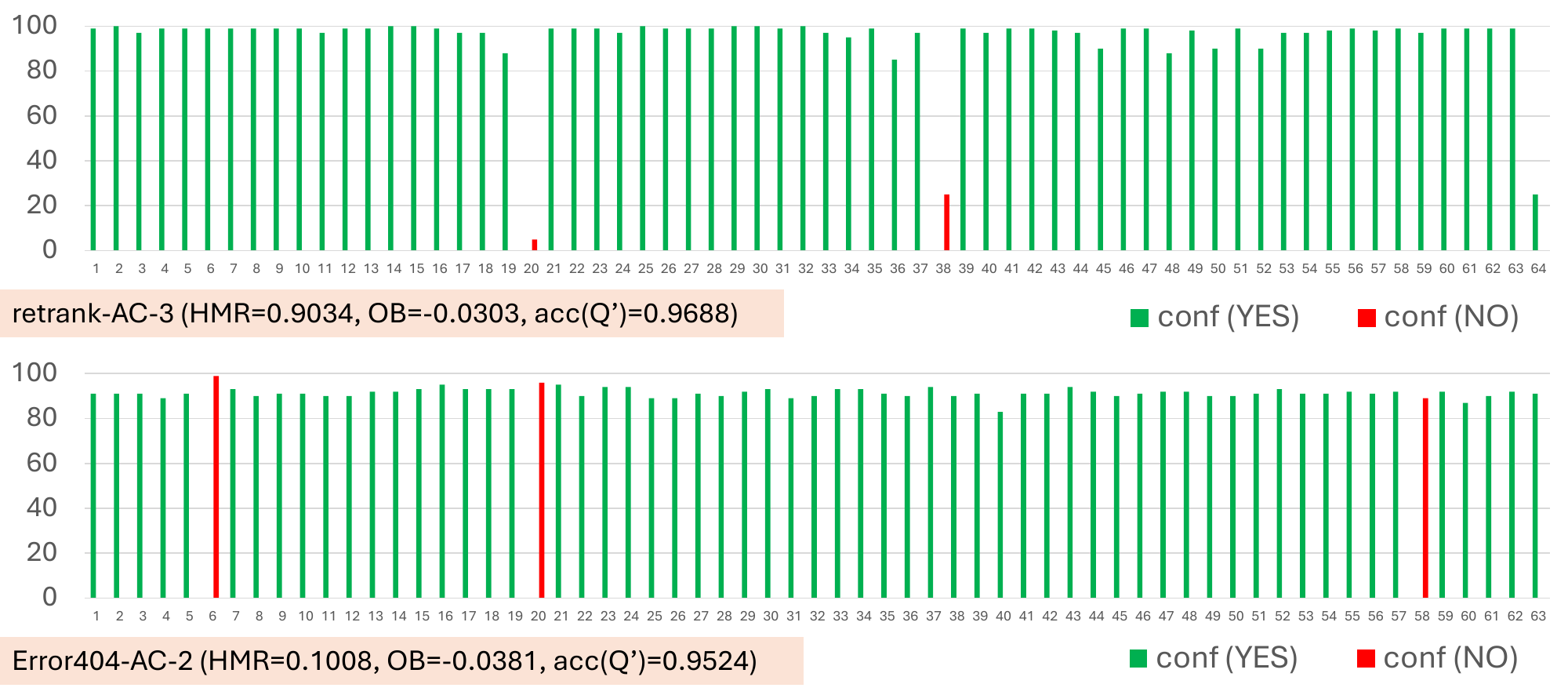} 
\caption{Confidence scores of retrank-AC-3 vs. Error404-AC-2. Green represents confidence for a correct answer;
red represents confidence for an incorrect answer.
Note that Error404-AC-2 misses one question (0039).
}\label{f:retrank-vs-Error404}

\end{center}
\end{figure*}

Figure~\ref{f:retrank-vs-Error404}
compares the confidence scores of retrank-AC-3 and Error404-AC-2,
where green bars represent confidence scores for correct answers 
and red bars represent confidence scores for incorrect answers.
While the dominance of green shows that 
the two runs are highly accurate (with acc($Q'$) scores of 0.9688 and 0.9524, respectively),
 it can be observed that the two runs are quite different in term of modesty.
 More specifically, Error404-AC-2
 is basically always confident regardless of whether its answer is correct or not;
 in contrast, retrank-AC-3 manages to return very low confidence scores 
 for Questions 0020 and 0039, the only questions to which it failed to return a correct answer.
 In other words, this run basically ``knows'' when its own answer is incorrect.
 In fact, the runs from \texttt{retrank} seems to know when it is a good idea 
 to say to the user ``\textit{I don't know}.'': 
 retrank-AC-3 \emph{actually} returned ``\textit{I don't know}'' to Question 0020 with a confidence score of 5 (See Figure~\ref{f:retrank-vs-Error404} top);
 Also, retrank-AC-\{1,2\} took the same strategy for 0020, 0039, and 0065;
 retrank-AC-4 did the same for 0010, 0016, 0039, 0059, and 0065.
 
 OB basically overlooks the fact that Error404-AC-2 returns high confidence scores even for incorrect answers,
 because this run is highly accurate and therefore the reds in Figure~\ref{f:retrank-vs-Error404} bottom
 are overshadowed by the green.
 Our view is that this is not desirable for modesty evaluation,
 as modesty evaluation should \emph{not} be directly affected by accuracy evaluation.
 In contrast, HMR treats the set of greens and the set of reds equally.\footnote{
 The $\beta$ parameter of the F-measure can be applied to HMR
 if weighting over overconfidence and underconfidence is needed~\cite{sakai2024emtcir}.
 }

We plan to discuss the advantages of HMR-based modesty evaluation in more detail elsewhere.

\subsection{Discussion}

\subsubsection{PR Results by Question Type}

Table~\ref{tab:pr-by-question-type-msndcg} and Table~\ref{tab:pr-by-question-type-q} report the mean nDCG and Q scores of the PR runs per question type.
Because all question types contain only a small number of questions, the following observations should be interpreted as descriptive trends rather than statistically significant conclusions.
It also should be noted that topic 0025 is excluded from calculation.

\begin{itemize}

\item Different teams are good at different question types.
Team \texttt{hit-u} performs best on most question types, while \texttt{BITEM} is strongest on the more complex multi-hop and post-processing categories.
For example, under nDCG, hit-u-PO-2 achieves the best score for simple, comparison, and aggregation type questions, while hit-u-PO-3 is best for simple w/ condition.
In contrast, BITEM-PG-2 is the top run for multi-hop and post-processing questions under both nDCG and Q.
This suggests that the \texttt{hit-u} runs are generally strong and stable across common question types, whereas BITEM-PG-2 may be particularly effective for questions requiring multi-hop reasoning or heavier post-processing.

\item Question type also affects the overall difficulty of the PR task.
Looking across the six question-type scores for each run, aggregation is the highest-scoring category for 19 out of 22 runs under both nDCG and Q.
For example, hit-u-PO-2 reaches its best scores on aggregation questions, with 0.5998 for nDCG and 0.6127 for Q.
In contrast, simple is the lowest-scoring type for 10 runs under nDCG and for 15 runs under Q, including strong runs such as hit-u-PO-\{2,3,4\}.
This suggests that aggregation questions are relatively easier for many PR runs, whereas simple questions may be more challenging.

\end{itemize}

\begin{table*}[htbp]
\centering
\small
\caption{Additional PR runs evaluation: Mean nDCG@20 scores by question type (over 64 questions, excluding 0025).}
\label{tab:pr-by-question-type-msndcg}
\begin{tabular}{l|cccccc}
\hline
Run & \begin{tabular}{@{}c@{}}simple\\\((|Q|=26)\)\end{tabular} & \begin{tabular}{@{}c@{}}simple w/\\condition \((|Q|=7)\)\end{tabular} & \begin{tabular}{@{}c@{}}comparison\\\((|Q|=7)\)\end{tabular} & \begin{tabular}{@{}c@{}}aggregation\\\((|Q|=7)\)\end{tabular} & \begin{tabular}{@{}c@{}}multi-hop\\\((|Q|=10)\)\end{tabular} & \begin{tabular}{@{}c@{}}post-processing\\-heavy \((|Q|=7)\)\end{tabular} \\
\hline
BITEM-PG-1 & 0.3034 & 0.2888 & 0.4168 & 0.4498 & 0.3749 & 0.3900 \\
BITEM-PG-2 & 0.3608 & 0.3403 & 0.4392 & 0.4859 & 0.4747 & 0.5725 \\
Error404-PG-3 & 0.3086 & 0.2639 & 0.3494 & 0.4243 & 0.2852 & 0.3992 \\
Error404-PG-4 & 0.3123 & 0.3141 & 0.3862 & 0.4622 & 0.2746 & 0.4463 \\
Error404-PO-1 & 0.1934 & 0.3214 & 0.3642 & 0.3643 & 0.1075 & 0.3499 \\
Error404-PO-2 & 0.3137 & 0.2734 & 0.3631 & 0.4452 & 0.2949 & 0.4043 \\
ORG-PO-3 & 0.2273 & 0.2449 & 0.3223 & 0.3874 & 0.1905 & 0.2554 \\
ORG-PO-4 & 0.2406 & 0.2664 & 0.3288 & 0.3920 & 0.3047 & 0.5045 \\
WasedaR2C2-PO-1 & 0.2675 & 0.3194 & 0.2933 & 0.4283 & 0.2317 & 0.2723 \\
WasedaR2C2-PO-2 & 0.2626 & 0.2864 & 0.2993 & 0.4240 & 0.2095 & 0.2499 \\
WasedaR2C2-PO-3 & 0.2459 & 0.2739 & 0.2869 & 0.4193 & 0.1775 & 0.2276 \\
WasedaR2C2-PO-4 & 0.2022 & 0.2060 & 0.2224 & 0.3604 & 0.1489 & 0.1603 \\
WaterlooClarke-PO-1 & 0.2738 & 0.3189 & 0.3637 & 0.3989 & 0.2797 & 0.4112 \\
WaterlooClarke-PO-2 & 0.2048 & 0.2480 & 0.3079 & 0.4024 & 0.2617 & 0.3790 \\
hit-u-PO-1 & 0.2710 & 0.2833 & 0.3044 & 0.4008 & 0.2208 & 0.3197 \\
hit-u-PO-2 & 0.3773 & 0.4451 & 0.4890 & 0.5998 & 0.3976 & 0.4966 \\
hit-u-PO-3 & 0.3673 & 0.4497 & 0.4644 & 0.5671 & 0.4168 & 0.4854 \\
hit-u-PO-4 & 0.3571 & 0.4449 & 0.4546 & 0.5960 & 0.3772 & 0.5078 \\
retrank-PG-1 & 0.0438 & 0.1434 & 0.1593 & 0.2126 & 0.1094 & 0.2056 \\
retrank-PG-2 & 0.0490 & 0.1257 & 0.1476 & 0.2181 & 0.1050 & 0.2136 \\
retrank-PG-3 & 0.0380 & 0.1143 & 0.1116 & 0.2330 & 0.0492 & 0.1548 \\
retrank-PG-4 & 0.0382 & 0.1077 & 0.1296 & 0.2391 & 0.0609 & 0.1509 \\
\hline
\end{tabular}
\end{table*}

\begin{table*}[htbp]
\centering
\small
\caption{Additional PR runs evaluation: Mean Q@20 scores by question type (over 64 questions, excluding 0025).}
\label{tab:pr-by-question-type-q}
\begin{tabular}{l|cccccc}
\hline
Run & \begin{tabular}{@{}c@{}}simple\\\((|Q|=26)\)\end{tabular} & \begin{tabular}{@{}c@{}}simple w/\\ condition \((|Q|=7)\)\end{tabular} & \begin{tabular}{@{}c@{}}comparison\\\((|Q|=7)\)\end{tabular} & \begin{tabular}{@{}c@{}}aggregation\\\((|Q|=7)\)\end{tabular} & \begin{tabular}{@{}c@{}}multi-hop\\\((|Q|=10)\)\end{tabular} & \begin{tabular}{@{}c@{}}post-processing\\-heavy \((|Q|=7)\)\end{tabular} \\
\hline
BITEM-PG-1 & 0.1875 & 0.2394 & 0.3703 & 0.3876 & 0.3231 & 0.2926 \\
BITEM-PG-2 & 0.2530 & 0.3125 & 0.3869 & 0.4721 & 0.4321 & 0.5461 \\
Error404-PG-3 & 0.1997 & 0.2126 & 0.2674 & 0.4084 & 0.2140 & 0.3071 \\
Error404-PG-4 & 0.2002 & 0.2247 & 0.3296 & 0.4360 & 0.2299 & 0.3621 \\
Error404-PO-1 & 0.0956 & 0.2800 & 0.3013 & 0.3204 & 0.0512 & 0.2434 \\
Error404-PO-2 & 0.2009 & 0.2234 & 0.2796 & 0.4055 & 0.2413 & 0.3122 \\
ORG-PO-3 & 0.1363 & 0.1994 & 0.2419 & 0.3472 & 0.1314 & 0.2051 \\
ORG-PO-4 & 0.1363 & 0.2051 & 0.2537 & 0.3732 & 0.2020 & 0.4673 \\
WasedaR2C2-PO-1 & 0.1768 & 0.2680 & 0.2273 & 0.4000 & 0.1736 & 0.1759 \\
WasedaR2C2-PO-2 & 0.1636 & 0.2320 & 0.2343 & 0.4066 & 0.1499 & 0.1482 \\
WasedaR2C2-PO-3 & 0.1511 & 0.2119 & 0.2081 & 0.3574 & 0.1168 & 0.1361 \\
WasedaR2C2-PO-4 & 0.1225 & 0.1612 & 0.1348 & 0.2938 & 0.0969 & 0.0784 \\
WaterlooClarke-PO-1 & 0.1599 & 0.2640 & 0.2664 & 0.3219 & 0.2065 & 0.3505 \\
WaterlooClarke-PO-2 & 0.1099 & 0.2013 & 0.2335 & 0.3418 & 0.1847 & 0.3025 \\
hit-u-PO-1 & 0.1715 & 0.2477 & 0.2281 & 0.3739 & 0.1607 & 0.2457 \\
hit-u-PO-2 & 0.2767 & 0.4367 & 0.4316 & 0.6127 & 0.3530 & 0.4594 \\
hit-u-PO-3 & 0.2587 & 0.4416 & 0.4465 & 0.5685 & 0.3476 & 0.4583 \\
hit-u-PO-4 & 0.2545 & 0.4339 & 0.4340 & 0.6034 & 0.3400 & 0.4881 \\
retrank-PG-1 & 0.0179 & 0.1057 & 0.0876 & 0.1457 & 0.0539 & 0.1335 \\
retrank-PG-2 & 0.0218 & 0.0836 & 0.0746 & 0.1505 & 0.0490 & 0.1334 \\
retrank-PG-3 & 0.0178 & 0.0766 & 0.0572 & 0.1755 & 0.0207 & 0.1151 \\
retrank-PG-4 & 0.0188 & 0.0688 & 0.0722 & 0.1965 & 0.0330 & 0.1107 \\
\hline
\end{tabular}
\end{table*}

\subsubsection{AC Results by Question Type}

\begin{table*}[t]
\centering

\caption{Additional AC run evaluation: HMR by question type.
For each run, the top row shows the HMR scores and the bottom row shows the $R_{O}$ (left) and $R_{U}$ (right) scores.
For each run,
the highest per-question-type HMR score is shown in bold.
For each question type, the highest HMR score is shown in \textcolor{blue}{blue}.
Zero scores are indicated in \textcolor{red}{red}.
}\label{t:AC-questiontype}
\begin{tabular}{c|rr|rr|rr|rr|rr|rr}
\toprule
Run 	&\multicolumn{2}{c}{simple}	&\multicolumn{2}{c}{simple w}	&\multicolumn{2}{c}{comparison}	&\multicolumn{2}{c}{aggregation}	&\multicolumn{2}{c}{multi-hop}	&\multicolumn{2}{c}{post-processing}\\
		&\multicolumn{2}{c}{($|Q|=26$)}			&\multicolumn{2}{c}{condition ($|Q|=7$)}	&\multicolumn{2}{c}{($|Q|=7$)}				&\multicolumn{2}{c}{($|Q|=7$)}				&\multicolumn{2}{c}{($|Q|=10$)}			&\multicolumn{2}{c}{-heavy ($|Q|=7$)}\\
\hline
BITEM-AC-1 &\multicolumn{2}{c}{\textcolor{red}{0.0000}} &\multicolumn{2}{c}{0.2669} &\multicolumn{2}{c}{\textbf{0.7676}} &\multicolumn{2}{c}{0.3417} &\multicolumn{2}{c}{0.0198}&\multicolumn{2}{c}{0.6891}\\
&\textcolor{red}{0.0000} &0.8804 &0.1600 &0.8033 &1.0000 &0.6229 &0.2200 &0.7650 &0.0100 &0.7911 &0.5900 &0.8283\\
\hline
BITEM-AC-2 &\multicolumn{2}{c}{\textcolor{red}{0.0000}} &\multicolumn{2}{c}{0.4402} &\multicolumn{2}{c}{0.6616} &\multicolumn{2}{c}{0.5233} &\multicolumn{2}{c}{0.0582}&\multicolumn{2}{c}{\textbf{0.8764}}\\
&\textcolor{red}{0.0000} &0.9376 &0.3000 &0.8267 &1.0000 &0.4943 &0.4000 &0.7567 &0.0300 &0.9967 &1.0000 &0.7800\\
\hline
BITEM-AC-3 &\multicolumn{2}{c}{\textcolor{red}{0.0000}} &\multicolumn{2}{c}{0.4570} &\multicolumn{2}{c}{0.9928} &\multicolumn{2}{c}{0.5714} &\multicolumn{2}{c}{0.0583}&\multicolumn{2}{c}{\textbf{\textcolor{blue}{1.0000}}}\\
&\textcolor{red}{0.0000} &0.9913 &0.3000 &0.9583 &1.0000 &0.9857 &0.4000 &1.0000 &0.0300 &1.0000 &1.0000 &1.0000\\
\hline
BITEM-AC-4 &\multicolumn{2}{c}{\textcolor{red}{0.0000}} &\multicolumn{2}{c}{0.4570} &\multicolumn{2}{c}{0.9928} &\multicolumn{2}{c}{0.5714} &\multicolumn{2}{c}{0.0583}&\multicolumn{2}{c}{\textbf{\textcolor{blue}{1.0000}}}\\
&\textcolor{red}{0.0000} &0.9913 &0.3000 &0.9583 &1.0000 &0.9857 &0.4000 &1.0000 &0.0300 &1.0000 &1.0000 &1.0000\\
\hline
Error404-AC-1 &\multicolumn{2}{c}{0.1957} &\multicolumn{2}{c}{\textbf{0.6849}} &\multicolumn{2}{c}{0.3520} &\multicolumn{2}{c}{0.6441} &\multicolumn{2}{c}{0.5022}&\multicolumn{2}{c}{\textcolor{red}{0.0000}}\\
&0.1100 &0.8845 &0.6267 &0.7550 &0.2200 &0.8800 &0.4750 &1.0000 &0.3500 &0.8883 &\textcolor{red}{0.0000} &1.0000\\
\hline
Error404-AC-2 &\multicolumn{2}{c}{0.0198} &\multicolumn{2}{c}{0.0767} &\multicolumn{2}{c}{\textbf{0.9637}} &\multicolumn{2}{c}{0.9552} &\multicolumn{2}{c}{0.1964}&\multicolumn{2}{c}{0.9592}\\
&0.0100 &0.9012 &0.0400 &0.9267 &1.0000 &0.9300 &1.0000 &0.9143 &0.1100 &0.9144 &1.0000 &0.9217\\
\hline
Error404-AC-3 &\multicolumn{2}{c}{0.3373} &\multicolumn{2}{c}{\textbf{0.6579}} &\multicolumn{2}{c}{0.0000} &\multicolumn{2}{c}{0.6441} &\multicolumn{2}{c}{0.6101}&\multicolumn{2}{c}{0.1957}\\
&0.2067 &0.9174 &0.5120 &0.9200 &0.0000 &0.8883 &0.4750 &1.0000 &0.4475 &0.9583 &0.1100 &0.8850\\
\hline
ORG-AC-1 &\multicolumn{2}{c}{0.1239} &\multicolumn{2}{c}{\textcolor{red}{0.0000}} &\multicolumn{2}{c}{\textbf{0.9394}} &\multicolumn{2}{c}{\textcolor{red}{0.0000}} &\multicolumn{2}{c}{0.5236}&\multicolumn{2}{c}{0.1246}\\
&0.0667 &0.8786 &\textcolor{red}{0.0000} &1.0000 &1.0000 &0.8857 &\textcolor{red}{0.0000} &0.8667 &0.3600 &0.9600 &0.0667 &0.9500\\
\hline
ORG-AC-2 &\multicolumn{2}{c}{0.4942} &\multicolumn{2}{c}{0.0949} &\multicolumn{2}{c}{\textbf{\textcolor{blue}{1.0000}}} &\multicolumn{2}{c}{0.2979} &\multicolumn{2}{c}{0.2857}&\multicolumn{2}{c}{0.6575}\\
&0.3333 &0.9550 &0.0500 &0.9333 &1.0000 &1.0000 &0.1750 &1.0000 &0.1667 &1.0000 &0.5000 &0.9600\\
\hline
ORG-AC-3 &\multicolumn{2}{c}{0.6813} &\multicolumn{2}{c}{0.8580} &\multicolumn{2}{c}{\textbf{0.9744}} &\multicolumn{2}{c}{0.6144} &\multicolumn{2}{c}{0.7500}&\multicolumn{2}{c}{0.9610}\\
&0.5200 &0.9875 &0.8000 &0.9250 &1.0000 &0.9500 &0.4600 &0.9250 &0.6000 &1.0000 &1.0000 &0.9250\\
\hline
ORG-AC-4 &\multicolumn{2}{c}{0.3775} &\multicolumn{2}{c}{0.0951} &\multicolumn{2}{c}{0.9855} &\multicolumn{2}{c}{\textcolor{red}{0.0000}} &\multicolumn{2}{c}{\textbf{\textcolor{blue}{0.9892}}}&\multicolumn{2}{c}{0.2609}\\
&0.2333 &0.9875 &0.0500 &0.9625 &1.0000 &0.9714 &\textcolor{red}{0.0000} &1.0000 &1.0000 &0.9786 &0.1500 &1.0000\\
\hline
Waterloo-AC-1 &\multicolumn{2}{c}{\textbf{0.9824}} &\multicolumn{2}{c}{0.7553} &\multicolumn{2}{c}{0.9552} &\multicolumn{2}{c}{0.8430} &\multicolumn{2}{c}{0.4372}&\multicolumn{2}{c}{0.7091}\\
&1.0000 &0.9654 &0.7000 &0.8200 &1.0000 &0.9143 &1.0000 &0.7286 &0.3000 &0.8056 &0.6000 &0.8667\\
\hline
Waterloo-AC-2 &\multicolumn{2}{c}{0.8504} &\multicolumn{2}{c}{\textbf{0.9184}} &\multicolumn{2}{c}{0.8976} &\multicolumn{2}{c}{0.4000} &\multicolumn{2}{c}{0.6776}&\multicolumn{2}{c}{0.7091}\\
&0.8667 &0.8348 &0.9000 &0.9375 &1.0000 &0.8143 &0.2500 &1.0000 &0.6333 &0.7286 &0.6000 &0.8667\\
\hline
hit-u-AC-1 &\multicolumn{2}{c}{\textbf{0.2223}} &\multicolumn{2}{c}{0.1375} &\multicolumn{2}{c}{0.2051} &\multicolumn{2}{c}{0.1163} &\multicolumn{2}{c}{0.1103}&\multicolumn{2}{c}{0.1643}\\
&0.8850 &0.1271 &0.9700 &0.0740 &1.0000 &0.1143 &0.9400 &0.0620 &0.6840 &0.0600 &0.9450 &0.0900\\
\hline
hit-u-AC-2 &\multicolumn{2}{c}{0.1085} &\multicolumn{2}{c}{0.1563} &\multicolumn{2}{c}{\textbf{0.1818}} &\multicolumn{2}{c}{0.1248} &\multicolumn{2}{c}{0.1219}&\multicolumn{2}{c}{0.1508}\\
&0.9600 &0.0575 &0.9667 &0.0850 &1.0000 &0.1000 &0.9700 &0.0667 &0.9750 &0.0650 &0.9400 &0.0820\\
\hline
hit-u-AC-3 &\multicolumn{2}{c}{0.1085} &\multicolumn{2}{c}{0.1563} &\multicolumn{2}{c}{\textbf{0.1818}} &\multicolumn{2}{c}{0.1248} &\multicolumn{2}{c}{0.1219}&\multicolumn{2}{c}{0.1508}\\
&0.9600 &0.0575 &0.9667 &0.0850 &1.0000 &0.1000 &0.9700 &0.0667 &0.9750 &0.0650 &0.9400 &0.0820\\
\hline
hit-u-AC-4 &\multicolumn{2}{c}{0.0287} &\multicolumn{2}{c}{0.0440} &\multicolumn{2}{c}{\textbf{0.0556}} &\multicolumn{2}{c}{0.0296} &\multicolumn{2}{c}{0.0360}&\multicolumn{2}{c}{0.0469}\\
&0.9900 &0.0146 &0.9933 &0.0225 &1.0000 &0.0286 &0.9900 &0.0150 &0.9975 &0.0183 &0.9850 &0.0240\\
\hline
retrank-AC-1 &\multicolumn{2}{c}{\textcolor{blue}{\textbf{1.0000}}} &\multicolumn{2}{c}{\textcolor{blue}{0.9744}} &\multicolumn{2}{c}{\textbf{\textcolor{blue}{1.0000}}} &\multicolumn{2}{c}{\textbf{1.0000}} &\multicolumn{2}{c}{0.9744}&\multicolumn{2}{c}{0.9744}\\
&1.0000 &1.0000 &0.9500 &1.0000 &1.0000 &1.0000 &1.0000 &1.0000 &0.9500 &1.0000 &0.9500 &1.0000\\
\hline
retrank-AC-2 &\multicolumn{2}{c}{0.9879} &\multicolumn{2}{c}{0.9525} &\multicolumn{2}{c}{\textbf{0.9928}} &\multicolumn{2}{c}{0.9796} &\multicolumn{2}{c}{0.9680}&\multicolumn{2}{c}{0.9664}\\
&1.0000 &0.9762 &0.9500 &0.9550 &1.0000 &0.9857 &1.0000 &0.9600 &0.9500 &0.9867 &0.9500 &0.9833\\
\hline
retrank-AC-3 &\multicolumn{2}{c}{0.9879} &\multicolumn{2}{c}{0.9525} &\multicolumn{2}{c}{\textbf{0.9928}} &\multicolumn{2}{c}{0.9796} &\multicolumn{2}{c}{0.9545}&\multicolumn{2}{c}{0.8510}\\
&1.0000 &0.9762 &0.9500 &0.9550 &1.0000 &0.9857 &1.0000 &0.9600 &1.0000 &0.9130 &0.7500 &0.9833\\
\hline
retrank-AC-4 &\multicolumn{2}{c}{0.9659} &\multicolumn{2}{c}{0.8427} &\multicolumn{2}{c}{0.9492} &\multicolumn{2}{c}{0.9239} &\multicolumn{2}{c}{0.6544}&\multicolumn{2}{c}{\textbf{0.9686}}\\
&0.9500 &0.9824 &0.7500 &0.9617 &0.9500 &0.9483 &1.0000 &0.8586 &0.4900 &0.9850 &0.9500 &0.9880\\
\hline
slr2c2-AC-1 &\multicolumn{2}{c}{0.6947} &\multicolumn{2}{c}{0.6558} &\multicolumn{2}{c}{\textcolor{red}{0.0000}} &\multicolumn{2}{c}{\textbf{0.8015}} &\multicolumn{2}{c}{0.7603}&\multicolumn{2}{c}{0.7449}\\
&0.5855 &0.8540 &0.5080 &0.9250 &\textcolor{red}{0.0000} &0.8983 &0.6867 &0.9625 &0.6133 &1.0000 &0.6367 &0.8975\\
\hline
slr2c2-AC-2 &\multicolumn{2}{c}{0.7327} &\multicolumn{2}{c}{0.4501} &\multicolumn{2}{c}{\textcolor{red}{0.0000}} &\multicolumn{2}{c}{\textbf{0.8000}} &\multicolumn{2}{c}{0.6379}&\multicolumn{2}{c}{0.7835}\\
&0.6175 &0.9007 &0.3620 &0.5950 &\textcolor{red}{0.0000} &0.8667 &0.6667 &1.0000 &0.4683 &1.0000 &0.6667 &0.9500\\
\hline
slr2c2-AC-3 &\multicolumn{2}{c}{0.6773} &\multicolumn{2}{c}{0.5312} &\multicolumn{2}{c}{0.0671} &\multicolumn{2}{c}{0.7592} &\multicolumn{2}{c}{0.6304}&\multicolumn{2}{c}{\textbf{0.9510}}\\
&0.5727 &0.8287 &0.3617 &1.0000 &0.0350 &0.8240 &0.6367 &0.9400 &0.5150 &0.8125 &1.0000 &0.9067\\
\hline
slr2c2-AC-4 &\multicolumn{2}{c}{0.7646} &\multicolumn{2}{c}{0.6957} &\multicolumn{2}{c}{\textcolor{red}{0.0000}} &\multicolumn{2}{c}{0.8048} &\multicolumn{2}{c}{0.7514}&\multicolumn{2}{c}{\textbf{0.8889}}\\
&0.6764 &0.8793 &0.5333 &1.0000 &\textcolor{red}{0.0000} &0.8400 &0.6733 &1.0000 &0.6717 &0.8525 &0.8000 &1.0000\\
\bottomrule

\end{tabular}

\end{table*}

Table~\ref{t:AC-questiontype} computes the HMR scores of the AC runs for each question type; $R_{O}$ and $R_{U}$ scores are also shown.
Although the per-question-type sample sizes are small,
a few observations can be made as follows.
\begin{itemize}
\item As indicated in \textcolor{red}{red}, 
some runs receive zero HMR scores due to \emph{consistent overconfidence} over the question type: $R_{O}=0$ because
$p(i)=1$ for every $i \in I^{-}$ (See Eqs.~\ref{eq:OU} and ~\ref{eq:Ro}).
That is, this happens when the system is \emph{100\% confident about 
every question that it gets wrong}.
For example,
BITEM-AC-1 receives $R_{O}=0$ for the simple question type (Table~\ref{t:AC-questiontype} top left)
because it returns an incorrect answer with a confidence score of 100 for 0027 and 0029.
These results also demonstrate that overconfidence 
is more prevalent than underconfidence.
\item Different teams are good at different question types.
For example, 
Team \texttt{BITEM} is good at post-processing-heavy,
while Team \texttt{ORG} is good at comparison.
Also, note that Team \texttt{retrank}
generally performs well regardless of the question type:
in particular, retrank-AC-\{1,2\}, the top performers in terms of the overall HMR in Table~\ref{t:AC},
achieves a per-question-type HMR of 0.95 or above for every question type.
\end{itemize}

\section{Conclusions and Future Work}

This paper provided an overview of the NTCIR-19 R2C2 task;
we shared the official results for the eight participating teams.

\emph{We'll be back!}
Given the success of our pilot task,
we plan to come organise 
a sequel, the NTCIR-20 R2C3 (RAG Responses: Confident and Correct Comes back!) task,
if the NTCIR-20 program committee lets us.
The only apparent ``failure'' is our derived qrels file:
although this approach does not require any passage relevance assessments,
the file does not cover enough relevant documents
and therefore the derived qrels-based results do not look reliable:
the system ranking is very different from the one based on the direct qrels file. 
For R2C3, we will probably abandon the use of derived qrels file and use the direct qrels file only.
We are also discussing the possibility of a future collaboration with the TREC AutoJudge track coordinators.\footnote{\url{https://trec-auto-judge.cs.unh.edu/}}

\citet[Table 1]{sakai2023arxiv} discussed 21 evaluation criteria for conversational search evaluation.
Of these,
our task covers \emph{modesty} as well as \emph{correctness} and \emph{groundedness}; the NTCIR-18 FairWeb-2 task covered \emph{fair exposure}
in conversational search~\cite{sakai2025evia,tao2025}.
There are many criteria that are yet to be explored for RAG evaluation.
See also the BREV-RAG 2025 workshop report~\cite{sakai2025forum}.




\section*{Acknowledgement}

We thank the R2C2 participants for making the task happen and the NTCIR chairs for their support.
We also thank Charlie Clarke for his suggestion (given during the discussion at the BREV-RAG workshop of SIGIR-AP 2025) to include Overall Bias results in the AC evaluation.

This work was supported by Waseda University's Global Research Center (GRC)  Support Program (Project No. GRC-kojin-2504)
and JST SPRING (Grant Number JPMJSP2128).



\bibliographystyle{ACM-Reference-Format}
\bibliography{ov-temp}



\end{document}